\documentclass[preprint,12pt,authoryear]{elsarticle}

\usepackage{amsmath,amssymb,amsfonts,amsthm}
\usepackage{booktabs}
\usepackage{array}
\usepackage{graphicx}
\usepackage{placeins}
\usepackage{float}
\usepackage{microtype}
\usepackage{xcolor}
\usepackage{hyperref}
\hypersetup{
  colorlinks=true,
  linkcolor=blue,
  citecolor=blue,
  urlcolor=blue,
  pdftitle={Measuring Trading Loss with Policy-Selected Transaction Data},
  pdfauthor={Wen-Ting Wang}
}

\theoremstyle{plain}
\newtheorem{proposition}{Proposition}[section]
\newtheorem{lemma}[proposition]{Lemma}
\newtheorem{corollary}[proposition]{Corollary}
\newtheorem{theorem}[proposition]{Theorem}
\theoremstyle{definition}

\newtheorem{assumption}[proposition]{Assumption}
\newtheorem{example}[proposition]{Example}
\theoremstyle{remark}
\newtheorem{remark}[proposition]{Remark}

\newcommand{\Ex}{\mathbb{E}}

\begin{document}

\begin{frontmatter}

\title{Measuring Trading Loss with Policy-Selected Transaction Data}

\author[nchu]{Wen-Ting Wang\fnref{fn1}}
\ead{egpivo@gmail.com}
\fntext[fn1]{Postdoctoral Researcher.}

\affiliation[nchu]{
  organization={Institute of Statistics, National Chung Hsing University},
  city={Taichung},
  country={Taiwan}}

\begin{abstract}
Transaction-based performance measures inherit the selection rule that
generates observed fills. This matters in programmable markets because
the policy being evaluated can change both the outcome attached to a
trade and whether a latent opportunity becomes a trade. We represent
latent opportunities as a marked point process and a trading policy as a
predictable output kernel. The resulting fill process has a
policy-selected compensator, so expected loss integrates a
policy-dependent mark against a policy-dependent measure. The framework
provides a common-path decomposition into changes on jointly served
opportunities and changes due to entry and exit from the observed tape.
It also states the identification boundary when only incumbent
transactions are observed. A known-truth numerical design uses shared
opportunity paths to evaluate the decomposition. Across a fixed validation
grid, dynamic fees frequently reduce observed adverse loss through
selected exits, including cases in which execution worsens on common
fills. Rankings based on loss can also differ from
service-constrained liquidity-provider surplus rankings. An application
to two years of Uniswap transaction data then uses sharp rectangular
completion bounds. The selected-tape ranking is descriptively clear but
becomes undetermined under a small conditional hidden-opportunity budget.
The results show when transaction-level policy comparisons require an
opportunity ledger or an explicit sensitivity analysis for unobserved
events.
\end{abstract}


\end{frontmatter}

\section{Introduction}
\label{sec:intro}

Many market-quality statistics are computed from executed transactions.
This is unproblematic when the trading protocol fixes the mapping from
market opportunities to observed fills. It is not innocuous when the
policy being evaluated also controls that mapping. A fee, routing, access,
or matching rule can change the outcome recorded on a transaction and
whether the transaction is observed at all. Comparisons formed on the
resulting tapes then combine two margins: performance conditional on
service and selection into service.

Programmable automated market makers (AMMs) make this measurement problem
explicit. Loss-versus-rebalancing (LVR) evaluates an AMM from the trades
that it executes \citep{milionis2022lvr}. For a passive committed
schedule, the schedule determines the inventory path and the transaction
tape records loss along that path. A programmable hook can instead alter
both the loss attached to a fill and whether a latent opportunity becomes
a fill \citep{uniswap2024hooks,campbell2025optimal,baggiani2025dynamic}.
Lower realized loss can therefore reflect better execution on comparable
opportunities, withdrawal from adverse opportunities, or both. These
mechanisms have different economic interpretations but can generate the
same observed statistic.

We formulate the problem as policy-selected financial event data. Latent
opportunities follow a marked point process with compensator
$\nu^\circ$, and policy $\pi$ maps each opportunity and pre-event state
into an execution outcome through a predictable output kernel $K^\pi$.
The observed fill process has compensator $\Lambda^\pi$. For adverse loss,
\[
    \Ex[A_T^\pi]
    =
    \Ex\!\int a_t^\pi\,d\Lambda^\pi
    =
    \Ex\!\int
    e_t^\pi(m,H_{t-}^\pi)\,
    \bar a_t^\pi(m,H_{t-}^\pi)\,
    \nu^\circ(dt,dm),
\]
where $e_t^\pi$ is fill incidence and $\bar a_t^\pi$ is the conditional
mean loss mark given a fill \citep{aalen1978,abgk1993}. The policy enters
both the mark and the measure of integration. This representation makes
clear why an observed loss contrast cannot, without further information,
be read as a contrast in conditional execution quality.

The framework supports two data regimes. In a common-path experiment,
policies face the same latent opportunities. The loss contrast can then be
decomposed sequentially into quantity and severity changes on common
fills, plus entry and exit from the observed tape. On a native transaction
tape, only the incumbent policy's selected process is observed. The
public-process law identifies selected compensators and descriptive
functionals, but not the latent opportunity flow and the counterfactual
policy kernel separately. Without an opportunity ledger or additional
structural restrictions, the full-opportunity policy ranking is generally
not identified.

We address this boundary with a transparent sensitivity analysis rather
than an imputed correction. Rectangular completion bounds place a budget
on hidden opportunity mass and yield a sharp interval for the
full-opportunity loss-per-service contrast. The associated breakdown
frontier reports the smallest admissible budget at which an observed
ranking can reverse. The budget is a sensitivity parameter, not an
estimate of rejected flow. Its role is to state how much missing event
mass the selected-tape conclusion can tolerate.

The paper makes three contributions. First, it provides a measurement
framework for transaction statistics when the policy under comparison
endogenizes the event-selection law. The marked-process representation
recovers canonical LVR in the passive committed-schedule case and extends
the object to programmable execution without treating the observed tape
as a policy-invariant sample.

Second, it gives an operational decomposition and identification analysis
for policy comparisons. Common-path replay separates changes on jointly
served opportunities from selection into and out of service. For native
data, an observational-equivalence result states what the selected law
does and does not identify, while the completion bounds translate that
failure into a computable ranking frontier. The methodological
contribution integrates three standard components for policy-selected
event data: a marked-process representation, a common-path decomposition,
and sharp completion sensitivity. Together they define the estimand,
separate observable mark and selection margins under shared replay, and
quantify ranking ambiguity when latent opportunities are unavailable.

Third, it evaluates the framework in both regimes. A known-truth numerical
study uses shared external-price paths and latent opportunity streams,
prespecified training, validation, and held-out seed blocks, and exact
ledger reconstruction. Across the fixed validation grid, paired mean
contrasts indicate that dynamic fees frequently lower observed adverse
loss through selected exits, including comparisons in empirically
supported calibration cells and cases in which execution on common fills
worsens. A held-out matched-service comparison further shows that lower
loss need not imply higher liquidity-provider surplus after fee sacrifice.
In two years of native Uniswap~v3 WETH--USDC transactions, the selected
ranking of the $5$ basis point (bp) and $30$\,bp pools is descriptively clear but
becomes undetermined under a small conditional hidden-mass budget.

\paragraph{Relation to the literature}
The application connects to work on LVR, dynamic fees, and fee competition
\citep{milionis2022lvr,campbell2025optimal,baggiani2025dynamic,baggiani2026competition}.
That literature studies passive loss, optimal fee responses, and
equilibrium policy design. The present question is different: what does a
transaction-based performance comparison measure when the fee rule also
changes which opportunities enter the transaction sample?

The statistical issue is related to sample selection and
choice-based sampling \citep{heckman1979,manskiLerman1977,manski1989}.
Here the selection rule is not a background sampling design. It is the
market policy being ranked, and its state path can alter later selection
as well as contemporaneous fills. The target is consequently a
policy-indexed marked functional rather than a fixed population mean
observed under one missing-data mechanism.

The native-data analysis is also related to partial identification and
sensitivity analysis \citep{horowitzManski1995,lee2009,manski2003,molinari2020}.
The rectangular bounds build on standard completion arguments
\citep{imbens2004,stoye2009,kaido2019,mastenPoirier2020}. Their purpose
here is application-specific: to map unobserved market opportunities into
a breakdown value for a transaction-based ranking.

Finally, limit-order-book and duration models provide nearby event-data
comparisons \citep{hasbrouck1991,madhavan1997,engle1998}. Some order-book
feeds record submitted, amended, canceled, and executed orders. Native AMM
tapes generally record executed on-chain fills but not routed-away demand,
abandoned intent, or counterfactual hook outputs. Duration and intensity
models often condition on an observed event process; in the present
setting, the policy under evaluation changes which events enter that
process.

The analysis does not imply that LVR is uninformative. It remains a valid
diagnostic for a committed passive schedule. Under programmable execution,
however, the statistic must be read with service, selection, fees, and
other policy cash flows. The object measured from transactions is
policy-specific unless the opportunity process or a sufficient selection
model is also observed.

\section{Policy-selected transaction data}
\label{sec:policy-selected}

This section defines the statistical objects required when observed
transactions are policy outputs rather than a fixed sample of
opportunities. The opening example isolates the two margins that the
marked-process representation will separate.

\begin{example}[Policy non-invariance of transaction-based loss]
\label{ex:noninvariance}
Two policies face the same latent opportunities. Partition opportunities
into a common-fill class $\mathcal C$ and a high-loss class $\mathcal H$.
On $\mathcal C$, both policies serve with identical conditional loss
marks. Policy $\pi_1$ rejects every opportunity in $\mathcal H$; policy
$\pi_0$ serves them. Then the common-fill contrast is zero, while the
selection contrast equals minus the loss that $\pi_0$ records on
$\mathcal H$. Observed adverse loss falls for $\pi_1$ even though
conditional execution quality on every commonly served opportunity is
unchanged.

Section~\ref{sec:num-lvr} finds the stronger empirical pattern
$\Delta_{\mathrm{common}}>0$ and $\Delta_{\mathrm{selection}}<0$: on the
held-out gap-versus-static contrast, execution on common fills actually
worsens ($+1{,}625$), while exits more than offset that deterioration
($-13{,}658$), yielding $\Delta A=-12{,}033$. Lower realized LVR is then a
property of the selected tape, not of better execution on a fixed fill
set.
\end{example}

The rest of this section defines the latent opportunity process, the
policy-output kernel, the selected-fill compensator, the common-path
decomposition that separates Example~\ref{ex:noninvariance} into mark and
selection margins, and the native-tape identification boundary. The
application retains passive opportunity marks $m$: they carry side,
external reference price, potential demand size, and opportunity type
needed to define tracking loss $\ell=\delta(P-\bar P)$.

\subsection{Latent opportunities and policy output kernel}
\label{sec:latent}

Fix a filtered probability space. Let $N^\circ(dt,dm)$ be the latent
marked point process of primitive opportunities with compensator
$\nu^\circ(dt,dm)$.

Policy $\pi$ maintains pre-event state $H_{t-}^\pi$ and produces output
\[
  Y_t^\pi
  =
  \big(I_t^\pi, Q_t^\pi, \bar P_t^\pi, \Phi_t^\pi, D_t^\pi\big),
\]
where $I_t^\pi=\mathbf 1\{Q_t^\pi>0\}$, $Q_t^\pi\ge0$ is AMM quantity
served, $\bar P_t^\pi$ is average execution price, $\Phi_t^\pi$ is fee
\emph{cash flow} (distinct from fee \emph{rate} $f_t^\pi$), and $D_t^\pi$
records the destination split across AMM, outside venue, and unserved
remainder. Outputs arise through a predictable kernel
$K_t^\pi(dy\mid m,H_{t-}^\pi)$, which may place mass on $Q=0$. The
implemented routing rule is deterministic conditional on $(m,H_{t-}^\pi)$;
no additional cross-policy coupling of routing randomization is required
in the simulator.

The \emph{policy-output process} $\tilde N^\pi(dt,dm,dy)$ has compensator
\begin{equation}
\label{eq:lambda-tilde}
  \tilde\Lambda^\pi(dt,dm,dy)
  =
  K_t^\pi(dy\mid m,H_{t-}^\pi)\,
  \nu^\circ(dt,dm).
\end{equation}
It records every latent event's policy output, including no-fill and
fully routed-away demand. Fill \emph{incidence} and AMM \emph{allocation
share} are distinct ledger objects (Section~\ref{sec:environment}).

\subsection{Selected fill measure and compensator}
\label{sec:selected-measure}

Let $\mathcal Y_+=\{y:Q(y)>0\}$. The \emph{AMM selected-fill process} is
the restriction
\begin{equation}
\label{eq:N-restrict}
  N^\pi(dt,dm,dy)
  =
  \mathbf 1\{Q(y)>0\}\,\tilde N^\pi(dt,dm,dy),
\end{equation}
with compensator
\begin{equation}
\label{eq:lambda-kernel}
  \Lambda^\pi(dt,dm,dy)
  =
  \mathbf 1\{Q(y)>0\}\,
  K_t^\pi(dy\mid m,H_{t-}^\pi)\,
  \nu^\circ(dt,dm).
\end{equation}
Define the sub-probability fill kernel
$K_{t,+}^\pi(B\mid m,H_{t-}^\pi)=K_t^\pi(B\cap\mathcal Y_+\mid m,H_{t-}^\pi)$
and fill incidence
\begin{equation}
\label{eq:incidence}
  e_t^\pi(m,H_{t-}^\pi)
  =
  K_{t,+}^\pi(\mathcal Y_+\mid m,H_{t-}^\pi)
  =
  \Pr^\pi(Q_t^\pi>0\mid m,H_{t-}^\pi).
\end{equation}
When $e_t^\pi>0$, define the conditional fill-output kernel
\begin{equation}
\label{eq:G-kernel}
  G_t^\pi(dy\mid m,H_{t-}^\pi,Q>0)
  =
  \frac{K_{t,+}^\pi(dy\mid m,H_{t-}^\pi)}
       {e_t^\pi(m,H_{t-}^\pi)},
  \qquad dy\subseteq\mathcal Y_+.
\end{equation}
On $\{e_t^\pi=0\}$, define $G_t^\pi$ arbitrarily; only the product
$e_t^\pi G_t^\pi=K_{t,+}^\pi$ enters integrals. Marginalizing over
$y\in\mathcal Y_+$,
\begin{equation}
\label{eq:factorize}
  \int_{\mathcal Y_+}\Lambda^\pi(dt,dm,dy)
  =
  e_t^\pi(m,H_{t-}^\pi)\,
  \nu^\circ(dt,dm).
\end{equation}
Under the maintained predictable marking kernel and restriction to
$\mathcal Y_+$, $N^\pi-\Lambda^\pi$ is the compensated integer-valued
random measure on $[0,T]\times\mathcal M\times\mathcal Y_+$.

\subsection{LVR, service, and cash-flow functionals}
\label{sec:functionals}

For each $(m,y,H_{t-}^\pi)$ with $y\in\mathcal Y_+$, define signed mark
$\ell_t^\pi(m,y,H_{t-}^\pi)$ using side and external price encoded in $m$,
Jordan components $a_t^\pi=\max\{\ell,0\}$, $b_t^\pi=\max\{-\ell,0\}$,
service $q(y)=Q(y)$, and fee cash flow $\phi(y)=\Phi(y)$. Path aggregates
against $N^\pi$ are
\begin{equation}
\label{eq:aggregates}
  \begin{aligned}
  L_T^\pi&=\int \ell\,dN^\pi,
  & A_T^\pi&=\int a\,dN^\pi,
  & B_T^\pi&=\int b\,dN^\pi,\\
  S_T^\pi&=\int q\,dN^\pi,
  & \mathrm{Fees}_T^\pi&=\int \phi\,dN^\pi.
  \end{aligned}
\end{equation}
with $L_T^\pi=A_T^\pi-B_T^\pi$. Destination and unserved accounting
integrate against $\tilde N^\pi$ and therefore retain events with $Q=0$.

\begin{remark}[Signed loss versus canonical LVR]
\label{rem:signed-lvr}
Canonical LVR is nonnegative in the passive arbitrage benchmark of
\citet{milionis2022lvr}. The paper's fill-level mark is the signed
execution transfer $\ell=\delta(P-\bar P)$, with Jordan components
$A=\int\max\{\ell,0\}\,dN$, $B=\int\max\{-\ell,0\}\,dN$, and
$L=A-B$. Negative fill-level or aggregate signed loss represents favorable
value transfer to the LP from noise or liquidity-taking flow, in the same
spirit as adverse-selection decompositions in dealer markets
\citep{glosten1985,hasbrouck1991}. Programmable policies change both
adverse and favorable flow composition, so the signed split is retained.
In the passive arbitrage-only limit, $B=0$ and $L=A$ recovers canonical
LVR (Lemma~\ref{lem:passive}). Outside that corner, signed $L$ is not
identical to canonical nonnegative LVR.
\end{remark}

At the latent-event level, for each $(m,H_{t-}^\pi)$ with
$e_t^\pi(m,H_{t-}^\pi)>0$,
\begin{align}
  \bar a_t^\pi(m,H_{t-}^\pi)
  &= \Ex^\pi\big[
     a_t^\pi(m,Y_t^\pi,H_{t-}^\pi)
     \mid Q_t^\pi>0,\,m,\,H_{t-}^\pi
     \big],
  \label{eq:abar}\\
  \bar q_t^\pi(m,H_{t-}^\pi)
  &= \Ex^\pi\big[
     q(Y_t^\pi)
     \mid Q_t^\pi>0,\,m,\,H_{t-}^\pi
     \big],
  \label{eq:qbar}
\end{align}
and, when $\bar q_t^\pi>0$,
\begin{equation}
\label{eq:cbar-def}
  \bar c_t^\pi
  =
  \bar a_t^\pi/\bar q_t^\pi
\end{equation}
(ratio of conditional means, not $\Ex[a/q\mid Q>0]$). On $\{e_t^\pi=0\}$,
set $\bar a_t^\pi=\bar q_t^\pi=\bar c_t^\pi=0$ so
$e_t^\pi\bar a_t^\pi=e_t^\pi\bar q_t^\pi\bar c_t^\pi=0$. Then
\begin{align}
  \Ex[A_T^\pi]
  &= \Ex\!\int
     e_t^\pi\,\bar a_t^\pi\,\nu^\circ(dt,dm),
  \label{eq:latent-A}\\
  \Ex[S_T^\pi]
  &= \Ex\!\int
     e_t^\pi\,\bar q_t^\pi\,\nu^\circ(dt,dm).
  \label{eq:latent-S}
\end{align}
LP-relative surplus is defined in Section~\ref{sec:divergence}
\eqref{eq:utility}.

\subsection{Compensator accounting}
\label{sec:compensator}

\begin{proposition}[Marked compensator accounting]
\label{prop:compensator-accounting}
Assume
\begin{equation}
\label{eq:integrability}
  \Ex\!\int_{[0,T]\times\mathcal M\times\mathcal Y_+}
  \Big(
    |a|+|b|+q+|\phi|
    + a^2+b^2+q^2+\phi^2
  \Big)\,
  \Lambda^\pi(dt,dm,dy)
  < \infty
\end{equation}
and that $K_t^\pi$ is predictable. Assume also that $a_t^\pi$, $b_t^\pi$,
$q$, and $\phi$ are predictable in $(t,\omega)$ and measurable in
$(m,y)$. Then
\begin{align}
  A_T^\pi
  &= \int a_t^\pi(m,y,H_{t-}^\pi)\,N^\pi(dt,dm,dy),
  \label{eq:A-path}\\
  A_T^\pi
  &= \int a_t^\pi\,\Lambda^\pi(dt,dm,dy)
     + M_{A,T}^\pi,
  \label{eq:comp-A}\\
  M_{A,T}^\pi
  &= \int a_t^\pi\,\big(N^\pi-\Lambda^\pi\big)(dt,dm,dy),
  \label{eq:MA}
\end{align}
and analogously for $B_T^\pi$, $S_T^\pi$, $L_T^\pi$, and
$\mathrm{Fees}_T^\pi$. Under \eqref{eq:integrability}, each
$(M_{\cdot,t}^\pi)_{0\le t\le T}$ is a square-integrable mean-zero
martingale. Consequently
\begin{equation}
\label{eq:expectation-bridge}
  \Ex[A_T^\pi]
  =
  \Ex\!\int a_t^\pi\,\Lambda^\pi(dt,dm,dy)
  =
  \Ex\!\int e_t^\pi\,\bar a_t^\pi\,\nu^\circ(dt,dm).
\end{equation}
\end{proposition}

Proofs of Proposition~\ref{prop:compensator-accounting} and of the
other central results in this section appear in
\ref{sec:appendix-proofs}. Ancillary constructions are deferred
to the Online Supplement.

Equation~\eqref{eq:expectation-bridge} is the formal statement of the
measurement problem: the mechanism controls both $a^\pi$ and
$\Lambda^\pi$. The compensation formula is standard; its role is that
realized LVR is an integral against a policy-selected measure, not
against a policy-invariant opportunity flow.

\subsection{Cross-policy decomposition under common-path replay}
\label{sec:decomposition}

Fix exogenous draws $\{(m_t,P_t)\}$ shared across policies. Each policy
$\pi_j$ evolves $H_{t-}^{\pi_j}$ and $(e^{\pi_j},\bar q^{\pi_j},\bar
c^{\pi_j})$ as functions of $(m,H_{t-}^{\pi_j})$. \emph{Common-path
replay} means identical exogenous $(m_t,P_t)$ with policy-specific state
and output paths recomputed under each $\pi_j$; common exogenous path
$\neq$ common endogenous state.

Define the \emph{common positive-incidence set}
\begin{equation}
\label{eq:common-support}
  \mathcal C
  =
  \big\{
    (t,\omega,m):
    e_t^{\pi_0}(m,H_{t-}^{\pi_0})>0
    \text{ and }
    e_t^{\pi_1}(m,H_{t-}^{\pi_1})>0
  \big\}.
\end{equation}
On $\mathcal C$, the conditional means $\bar q^{\pi_j}$ and
$\bar c^{\pi_j}$ are well defined. On the complement, at least one policy
has zero incidence; the product $e^{\pi_j}\bar q^{\pi_j}\bar c^{\pi_j}$
vanishes, but the three sequential terms below depend on how
$\bar q^{\pi_j},\bar c^{\pi_j}$ are extended off $\{e^{\pi_j}>0\}$. We
therefore decompose only on $\mathcal C$ and isolate the remainder.

\begin{proposition}[Common-support sequential decomposition]
\label{prop:decomposition}
On a shared exogenous path, relative to reference policy $\pi_0$,
\begin{equation}
\label{eq:sequential}
  e^{\pi_1}\bar q^{\pi_1}\bar c^{\pi_1}
  - e^{\pi_0}\bar q^{\pi_0}\bar c^{\pi_0}
  =
  (e^{\pi_1}-e^{\pi_0})\bar q^{\pi_0}\bar c^{\pi_0}
  + e^{\pi_1}(\bar q^{\pi_1}-\bar q^{\pi_0})\bar c^{\pi_0}
  + e^{\pi_1}\bar q^{\pi_1}(\bar c^{\pi_1}-\bar c^{\pi_0}),
\end{equation}
pointwise on $\mathcal C$. Integrating against $\nu^\circ$ and taking
expectations,
\begin{equation}
\label{eq:delta-A}
  \Delta\Ex[A]
  =
  \Delta_{\mathrm{inc},\mathcal C}
  + \Delta_{\mathrm{qty},\mathcal C}
  + \Delta_{\mathrm{sev},\mathcal C}
  + \Delta_{\mathrm{off}},
\end{equation}
where
\begin{align}
  \Delta_{\mathrm{inc},\mathcal C}
  &= \Ex\!\int_{\mathcal C}
     (e^{\pi_1}-e^{\pi_0})\bar q^{\pi_0}\bar c^{\pi_0}\,
     \nu^\circ(dt,dm),
  \label{eq:delta-inc}\\
  \Delta_{\mathrm{qty},\mathcal C}
  &= \Ex\!\int_{\mathcal C}
     e^{\pi_1}(\bar q^{\pi_1}-\bar q^{\pi_0})\bar c^{\pi_0}\,
     \nu^\circ(dt,dm),
  \label{eq:delta-qty}\\
  \Delta_{\mathrm{sev},\mathcal C}
  &= \Ex\!\int_{\mathcal C}
     e^{\pi_1}\bar q^{\pi_1}(\bar c^{\pi_1}-\bar c^{\pi_0})\,
     \nu^\circ(dt,dm),
  \label{eq:delta-sev}\\
  \Delta_{\mathrm{off}}
  &= \Ex\!\int_{\mathcal C^c}
     \big(
       e^{\pi_1}\bar q^{\pi_1}\bar c^{\pi_1}
       - e^{\pi_0}\bar q^{\pi_0}\bar c^{\pi_0}
     \big)\,
     \nu^\circ(dt,dm).
  \label{eq:delta-off}
\end{align}
The total contrast $\Delta\Ex[A]$ is well defined and independent of
off-support extensions; $\Delta_{\mathrm{off}}$ captures
\emph{entry/exit or support-selection margin}. This is an
\emph{expected policy-contrast decomposition built from common-path
counterfactual replay}, not a native-data identity; the integrand
identity \eqref{eq:sequential} holds pointwise on $\mathcal C$, while
\eqref{eq:delta-A} is a population decomposition. The split on
$\mathcal C$ is reference- and ordering-dependent. Symmetric averaging
over factor orderings is possible; empirical implementation and support
conditions are described in the Online Supplement.
\end{proposition}

\begin{corollary}[Deterministic routing engine]
\label{cor:deterministic-decomp}
In the deterministic routing engine, $e^\pi\in\{0,1\}$ and the
conditional output kernel is degenerate on $\mathcal C$. The integrand
decomposition \eqref{eq:sequential} is therefore evaluated directly from
the common-path replay ledger. On $\mathcal C$ both policies serve, so
$e^{\pi_0}=e^{\pi_1}=1$ and $\Delta_{\mathrm{inc},\mathcal C}=0$; extensive
margin mass appears entirely in $\Delta_{\mathrm{off}}$, split empirically
into \emph{entry} (only $\pi_1$ fills) and \emph{exit} (only $\pi_0$ fills).
Fundamental demand events are logged for every latent opportunity
(including $Q=0$). Arbitrage opportunities are retained in the common-path
ledger whether or not they activate a fill, so that inactive and active
arbitrage rows share the same exogenous opportunity clock. Validation-grid
tables report the arbitrage activation and fill-set contrast when inactive
arbitrage rows are not retained in a given export.
\end{corollary}

For loss per unit service,
\begin{equation}
\label{eq:M-ratio}
  M_T^\pi
  =
  \frac{\Ex[A_T^\pi]}{\Ex[S_T^\pi]}.
\end{equation}
A service-weighted change-of-measure representation and its composition
decomposition are provided in the Online Supplement
\citep{oaxaca1973}; do not apply \eqref{eq:delta-A} directly to ratios.

\subsection{Native-tape identification boundary}
\label{sec:native-id}

Native tapes do not observe the full structural mark $m$. Routed-away
potential size, rejected opportunities, opportunity type, and external
reference price may be absent or require off-chain joins. Define an
\emph{observable mark map} $z=\psi(m,y)$ and the \emph{public selected
process}
\begin{equation}
\label{eq:N-obs}
  N^{\pi,\mathrm{obs}}(dt,dz)
  =
  \int \mathbf 1\{\psi(m,y)\in dz\}\,
  N^\pi(dt,dm,dy).
\end{equation}
Define the \emph{structural pushforward}
\begin{equation}
\label{eq:Lambda-bar-obs}
  \bar\Lambda^{\pi,\mathrm{obs}}(dt,dz)
  =
  \int \mathbf 1\{\psi(m,y)\in dz\}\,
  \Lambda^\pi(dt,dm,dy).
\end{equation}
Let $\mathbb F^{\pi,\mathrm{obs}}$ be the canonical filtration generated
by $N^{\pi,\mathrm{obs}}$. Its compensator is the
$\mathbb F^{\pi,\mathrm{obs}}$-dual predictable projection
\begin{equation}
\label{eq:Lambda-obs}
  \Lambda^{\pi,\mathrm{obs}}
  =
  {}^{p,\mathbb F^{\pi,\mathrm{obs}}}
  \bar\Lambda^{\pi,\mathrm{obs}}.
\end{equation}

\begin{assumption}[Observed-filtration product condition]
\label{ass:obs-product}
The canonical public filtration is
$\mathbb F^{\pi,\mathrm{obs}}=\sigma(N^{\pi,\mathrm{obs}}_s:s\le t)$
(completed as usual). The structural pushforward
$\bar\Lambda^{\pi,\mathrm{obs}}$ is
$\mathbb F^{\pi,\mathrm{obs}}$-predictable, so
$\Lambda^{\pi,\mathrm{obs}}=\bar\Lambda^{\pi,\mathrm{obs}}$ up to
predictable indistinguishability. This product condition is maintained for
the identification boundary below; it is not inferred from one finite
tape.
\end{assumption}

Under Assumption~\ref{ass:obs-product}, common-path simulation retains the
full $(m,y)$ ledger and therefore the structural objects $\Lambda^\pi$,
$\nu^\circ$, and $K_t^\pi$; native tapes identify only the public law and
its canonical compensator.

\begin{proposition}[Public-process law and factor non-identification]
\label{prop:native-nonid}
Under Assumption~\ref{ass:obs-product}:
\begin{enumerate}
\item[(i)] The law of the public selected process $N^{\pi,\mathrm{obs}}$
determines its canonical observed-filtration compensator
$\Lambda^{\pi,\mathrm{obs}}$, up to predictable indistinguishability. It
does \emph{not} generally determine the full structural compensator
$\Lambda^\pi(dt,dm,dy)$, the latent opportunity measure $\nu^\circ$, or
the policy kernel $K_t^\pi$.
\item[(ii)] A finite native tape estimates features of the public selected
law; it does not identify the factorization of $\Lambda^\pi$ into
$\nu^\circ$ and $K_t^\pi$, nor the structural selected process
$N^\pi(dt,dm,dy)$.
\item[(iii)] Cross-policy decomposition \eqref{eq:delta-A} is not
identified from unrelated native tapes without additional structural
restrictions, a common latent opportunity ledger, or valid cross-policy
replay.
\end{enumerate}
\end{proposition}

Theorem~\ref{thm:selected-equivalence} in
\ref{sec:appendix-proofs} strengthens~(i)--(ii) by an explicit
feasible augmentation that leaves the public selected law unchanged while
changing latent opportunity mass. Corollary~\ref{cor:ranking-nonid}
constructs two admissible hidden completions with identical native
selected laws but different completed loss-per-service rankings.

\begin{remark}[Observational equivalence]
\label{rem:sign-reversal}
Observationally equivalent hidden completions can reverse completed
loss-per-service rankings while leaving selected-tape laws unchanged
(Online Supplement, Section~``Sign-reversal example'';
Corollary~\ref{cor:ranking-nonid}).
\end{remark}

A companion rectangular sensitivity analysis bounds how native-tape
rankings may change under delimited unexecuted mass
(Section~\ref{sec:empirical}; \ref{sec:appendix-proofs}).

\subsection{Passive recovery and selection degeneracy}
\label{sec:passive}

\begin{lemma}[Passive limit]
\label{lem:passive}
For a constant-product pool under the diffusion assumptions of
\citet{milionis2022lvr}, along a sequence of arbitrage-only discrete
models whose event-clock mesh $\Delta_n\to0$ and execution band
$f_n\to0$, with the pool repriced to the external price at each arbitrage
event and fixed liquidity, every served opportunity has $e^\pi\equiv1$ on
the arbitrage support, unserved and favorable fundamental flow are
absent, $B_T^\pi=0$, and $A_T^\pi=L_T^\pi$ converges to canonical LVR
with rate $\sigma^2/8$ per unit pool value.
\end{lemma}

\begin{lemma}[Favorable-fill feasibility boundary]
\label{lem:boundary}
Under marginal routing with outside cost $c$ and fee rate $f<c$, LP-
favorable fundamental fills ($\ell<0$) are possible; if $f_t\ge c$ at
every fill, $B_T^\pi=0$ and $L_T^\pi=A_T^\pi\ge0$.
\end{lemma}

\begin{proposition}[Inactivity convergence]
\label{prop:inactivity}
Let $N_T^\pi$ be the number of selected fills by time $T$. Define
\begin{equation}
\label{eq:GT}
  G_T(\pi)
  =
  \max_{k\le N_T^\pi}\big|\bar P_k^\pi-P_k\big|,
\end{equation}
with the empty maximum set to $0$, and
\begin{equation}
\label{eq:QT}
  Q_T(\pi)
  =
  \sum_{k\le N_T^\pi}\big|Q_k^\pi\big|.
\end{equation}
If a policy sequence satisfies $\Ex[G_T(\pi_n)Q_T(\pi_n)]\to0$, then
$\Ex[A_T^{\pi_n}]\to0$. If additionally $\Ex[Q_T(\pi_n)]\to0$ and
$0\le S_T(\pi_n)\le Q_T(\pi_n)$ pathwise, then $\Ex[S_T^{\pi_n}]\to0$.
\end{proposition}

Low $\Ex[A_T^\pi]$ can arise from lower incidence $e^\pi$, a lower
conditional mark $\bar a^\pi$, or both. Near-shutdown is a primitive
assumption on the policy class, not a consequence of bounded fees alone
(Online Supplement, Corollary~``Gross-loss shutdown degeneracy'').

\subsection{Service-constrained LP surplus}
\label{sec:frontier}
\label{sec:divergence}
\label{sec:utility}

Because $K_t^\pi$ controls which opportunities become fills, loss cannot be
ranked without reporting or constraining service. Define
\begin{equation}
\label{eq:frontier}
  F_\Pi(s)
  =
  \sup\big\{
    \Ex[U_T^{\mathrm{rel}}(\pi)] :
    \pi\in\Pi,\ \Ex[S_T^\pi]\ge s
  \big\}.
\end{equation}
On a finite policy grid, an exact shortfall penalty recovers constrained
optima (Online Supplement, Proposition~``Finite-grid exact penalty''). In the
fee-only engine,
\begin{equation}
\label{eq:utility}
  U_T^{\mathrm{rel}}(\pi)
  =
  \mathrm{Fees}_T^\pi + B_T^\pi - A_T^\pi.
\end{equation}
Even at matched $\Ex[S_T^\pi]$, lower adverse loss need not imply higher
LP-relative surplus: fee revenue and favorable marks enter separately.

\section{Known-truth computational study}
\label{sec:numerical}
\label{sec:environment}
\label{sec:results}

The computational study evaluates the measurement framework when the
latent opportunity ledger is known. Common-path replay identifies the
mark-versus-selection decomposition. A second exercise then hides that
ledger and applies the same rectangular sensitivity procedure used later
on native transaction data. This design separates validation of the
decomposition from evaluation of the selected-tape procedure.

\subsection{Market environment and policy families}
\label{sec:num-environment}

Fee-only hooks run on a native constant-product curve with
state-dependent fees, marginal routing against an outside venue, and
closed-form arbitrage in the Campbell fee-design environment
\citep{campbell2025optimal}. Liquidity is fixed within each calibrated
cell.

The \emph{policy-output process} $\tilde N^\pi$ records every latent
event, including $Q=0$; AMM loss, service, and fees integrate against
$N^\pi=\mathbf 1\{Q>0\}\tilde N^\pi$. Destination splits integrate
against $\tilde N^\pi$. Each seed draws one external price path and one
latent opportunity stream. Policies share exogenous $(m_t,P_t)$ but
evolve separate $H_{t-}^{\pi_j}$ and kernels $K^{\pi_j}$
(Proposition~\ref{prop:decomposition}).

Policy families are static fee $f_0$ and gap-sensitive $(f_0,\alpha)$.
Defensive fees are excluded from the present analysis.

\begin{figure}[t]
\centering
\small
\[
\begin{gathered}
N^\circ(dt,dm)
\xrightarrow{\;K_t^\pi(dy\mid m,H_{t-}^\pi)\;}
\tilde N^\pi(dt,dm,dy),\\[0.45em]
\tilde N^\pi(dt,dm,dy)
\xrightarrow{\;\mathbf 1\{Q>0\}\;}
N^\pi(dt,dm,dy).
\end{gathered}
\]
\begin{minipage}{0.92\textwidth}
\centering
$\tilde N^\pi$ records destination splits (AMM / CEX / unserved);\\
$N^\pi$ integrates to $A_T^\pi$, $S_T^\pi$, Fees, and
$U^{\mathrm{rel}}$.
\end{minipage}
\caption{\textbf{Conceptual pipeline.} Latent opportunities carry marks $m$.
Policy $\pi$ produces outputs through $K^\pi$; the AMM selected-fill
process retains fills with $Q>0$.}
\label{fig:conceptual}
\end{figure}

\subsection{Calibration and experimental design}
\label{sec:num-design}

Fifty-four cells are calibrated to activity and arbitrage-compatibility
targets (Online Supplement Table~``Calibration''). Support strata
(supported / sparse / unobserved) classify empirical joint support of the
\emph{calibration inputs}, not of the policy counterfactual. Prespecified
seed blocks are training $[20000,20100)$, validation $[40000,40200)$, and
final held-out $[91000,91400)$. Policy selection uses training; mechanism
evidence uses validation; the matched-service reversal exhibit uses the
final block. No post-training retuning.

Primary estimands are paired means of
$\Delta A=\Delta_{\mathrm{qty},\mathcal C}+\Delta_{\mathrm{sev},\mathcal C}
+\Delta_{\mathrm{entry}}+\Delta_{\mathrm{exit}}$ and the aggregates
\[
  \Delta_{\mathrm{common}}
  =
  \Delta_{\mathrm{qty},\mathcal C}+\Delta_{\mathrm{sev},\mathcal C},
  \qquad
  \Delta_{\mathrm{selection}}
  =
  \Delta_{\mathrm{entry}}+\Delta_{\mathrm{exit}}.
\]
The design yields $54\times5=270$ gap-versus-static cell--target
comparisons on the validation grid.

\subsection{Validation}
\label{sec:num-validation}
\label{sec:results-passive}

Table~\ref{tab:passive-recovery} reports the passive-limit validation:
zero-fee arbitrage-only episodes recover $\sigma^2/8$ within $0.13\%$
across three volatility levels (300/300 accounting identities hold). On
the held-out ledger, each of 400 seeds reconstructs $\Delta A$ from the
four components to machine tolerance
(Corollary~\ref{cor:deterministic-decomp}).

\begin{table}[t]
\centering
\caption{Passive-limit validation: canonical LVR rate. Entries are
episode means of $A/V_0$ versus the continuous-time target
$\sigma^2/8$.}
\label{tab:passive-recovery}
\begin{tabular}{@{}lrrr@{}}
\toprule
$\sigma$ & Simulated rate & Theoretical rate & Relative error \\
\midrule
0.48 & 0.000552 & 0.000552 & $0.05\%$ \\
0.64 & 0.000981 & 0.000982 & $0.07\%$ \\
0.92 & 0.002027 & 0.002029 & $0.12\%$ \\
\bottomrule
\end{tabular}
\end{table}

\subsection{How dynamic fees change observed LVR}
\label{sec:num-lvr}
\label{sec:results-decomp}
\label{sec:results-grid}

\begin{figure}[t]
\centering
\includegraphics[width=\textwidth]{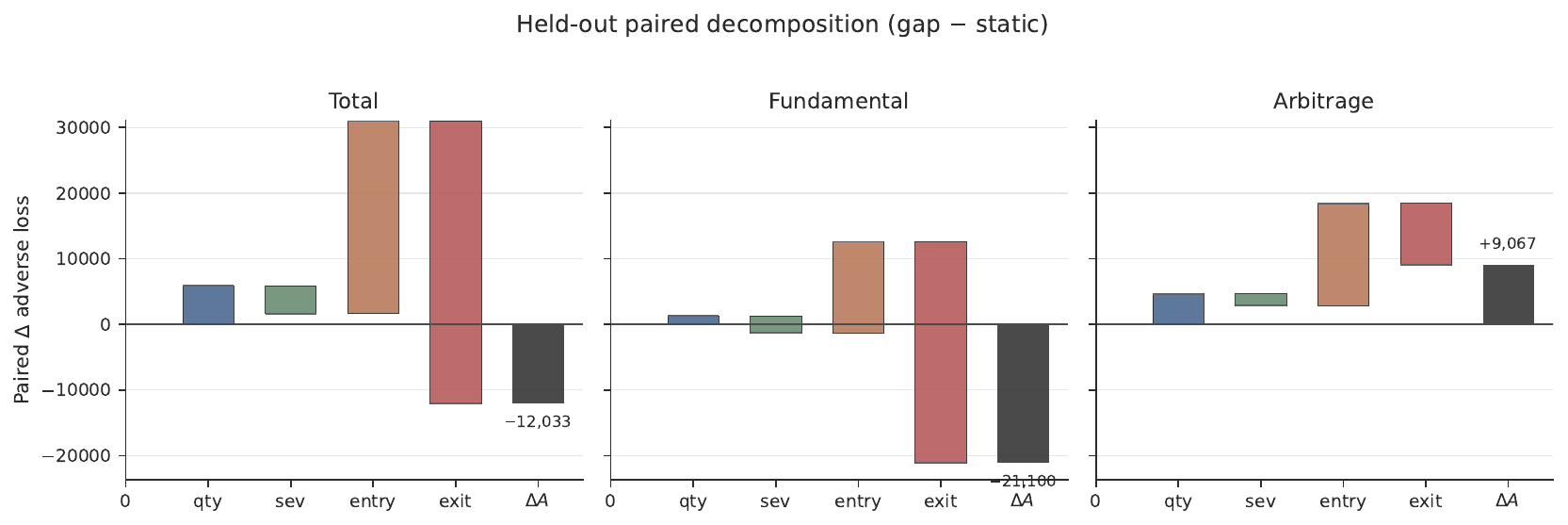}
\caption{Signed waterfall for the held-out gap-minus-static contrast
(400 paired seeds). Intermediate bars are cumulative contributions from
common-fill quantity, common-fill severity, entry, and exit; the final
bar is the total contrast $\Delta A$, annotated on each panel.}
\label{fig:waterfall}
\end{figure}

\paragraph{Held-out case}
Figure~\ref{fig:waterfall} and Table~\ref{tab:decomposition} report the
paired gap-minus-static contrast on the final held-out block
$[91000,91400)$ at an empirically unobserved mechanism-boundary cell
($\sigma=0.92$, $z=0.03$, fast; gap $(f_0=0.001,\alpha=2)$ versus static
$f_0=0.0035$). Components reconstruct the total adverse-loss contrast
seed by seed. Aggregating the four margins yields the headline mechanism
\begin{equation*}
  \Delta_{\mathrm{common}}
  =
  +1{,}625
  >0,
  \qquad
  \Delta_{\mathrm{selection}}
  =
  -13{,}658
  <0,
\end{equation*}
so $\Delta A=-12{,}033$. Common fills worsen on net; exits more than
offset that deterioration. The fundamental leg drives the exit margin
($\Delta A_{\mathrm{fund}}\approx-21{,}100$), while the arbitrage leg
moves opposite ($\Delta A_{\mathrm{arb}}\approx+9{,}067$).

\begin{table}[t]
\centering
\caption{Paired decomposition of adverse loss (gap $-$ static). Entries
are paired means over 400 held-out seeds; parentheses report paired
standard errors. Components reconstruct the total adverse-loss contrast
seed by seed to numerical tolerance. The held-out state lies outside
direct empirical joint support.}
\label{tab:decomposition}
\begin{tabular}{@{}lrrr@{}}
\toprule
Component & Total & Fundamental & Arbitrage \\
\midrule
Common-fill quantity
  & 5{,}922 & 1{,}271 & 4{,}651 \\
  & {\footnotesize(84)} & {\footnotesize(20)} & {\footnotesize(68)} \\
Common-fill severity
  & $-$4{,}297 & $-$2{,}529 & $-$1{,}768 \\
  & {\footnotesize(614)} & {\footnotesize(526)} & {\footnotesize(91)} \\
Entry
  & 29{,}383 & 13{,}834 & 15{,}549 \\
  & {\footnotesize(373)} & {\footnotesize(178)} & {\footnotesize(199)} \\
Exit
  & $-$43{,}041 & $-$33{,}676 & $-$9{,}366 \\
  & {\footnotesize(486)} & {\footnotesize(415)} & {\footnotesize(86)} \\
\midrule
Total $\Delta A$
  & $-$12{,}033 & $-$21{,}100 & 9{,}067 \\
  & {\footnotesize(938)} & {\footnotesize(674)} & {\footnotesize(305)} \\
\bottomrule
\end{tabular}
\end{table}

\begin{figure}[t]
\centering
\includegraphics[width=\textwidth]{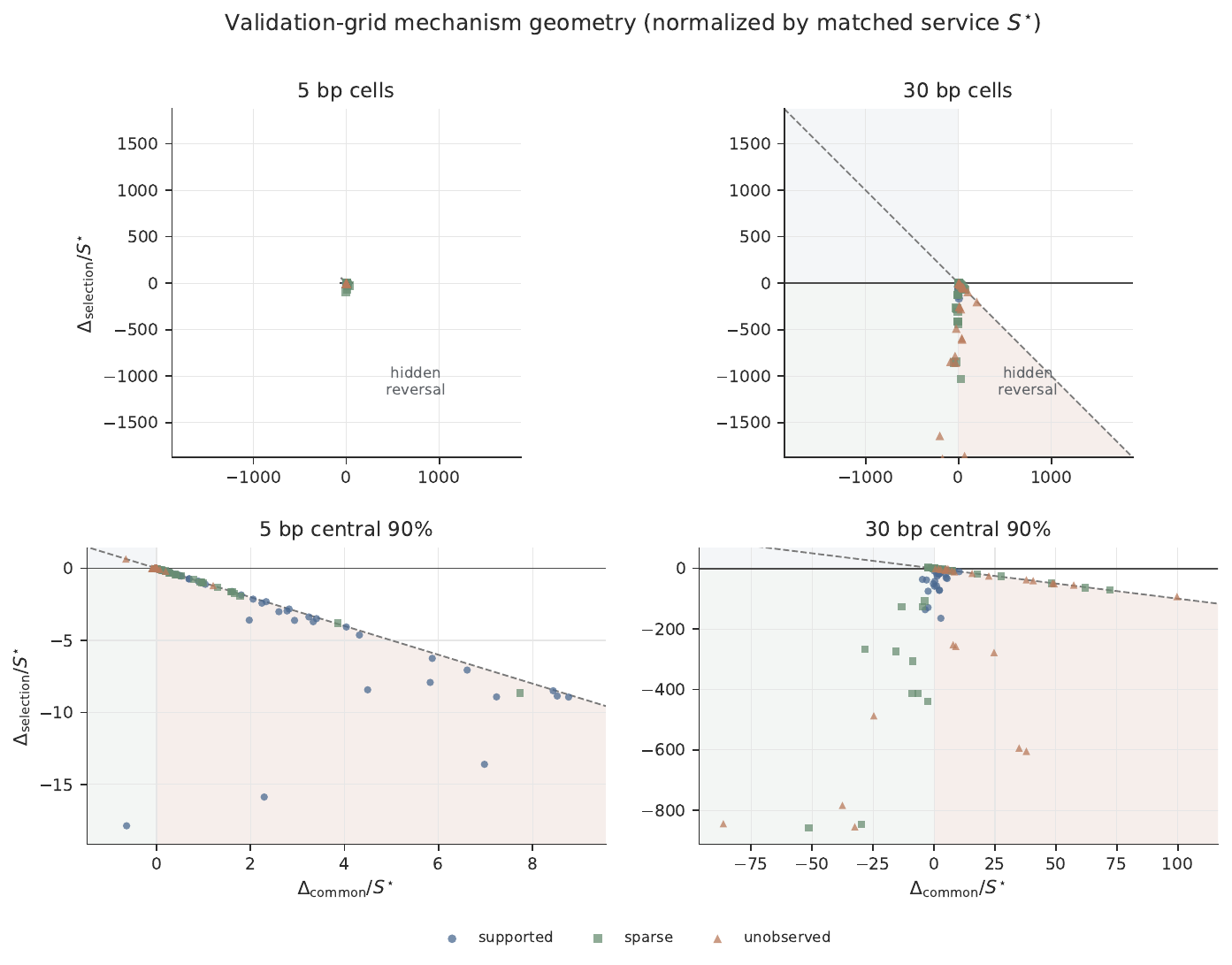}
\caption{Mechanism scatter for 270 gap-versus-static cell--target
comparisons on the validation seed block $[40000,40200)$. Axes are
normalized by the matched service target $S^\star$. Markers denote
calibration-cell support. Bottom panels zoom to the central $90\%$ of
comparisons.}
\label{fig:mechanism-scatter}
\end{figure}

\paragraph{Validation-grid geometry}
Figure~\ref{fig:mechanism-scatter} plots every validation cell--target
comparison in the normalized plane
$(\Delta_{\mathrm{common}}/S^\star,\Delta_{\mathrm{selection}}/S^\star)$,
where $S^\star$ is the matched service target for that comparison, with
reference lines $y=0$ and $y=-x$ (where $\Delta A=0$). Top panels show the
full range; bottom panels zoom to the central $90\%$ of points. Shaded
regions mark common-fill improvement ($x<0$, $y>0$), joint improvement
($x<0$, $y<0$), and hidden reversal ($x>0$, $y<-x$). Most directly
supported lower-loss comparisons lie in the hidden-reversal region:
common-fill loss increases, while policy-selected exits more than offset
the deterioration.

Table~\ref{tab:grid-mechanism} summarizes mean-based mechanism
frequencies on the same fixed grid. Among the 201 comparisons with
$\Delta A<0$, selection dominates in 84\% and hidden reversal occurs in
70\%; both shares are higher among comparisons in supported calibration
cells (95\% and 87\%). These are descriptive mean-classification
frequencies, not population inference.

\begin{table}[t]
\centering
\caption{Support-stratified summary of mean-based mechanism
classification (270 cell--target comparisons; 200 validation seeds).
Shares are among comparisons with $\Delta A<0$.}
\label{tab:grid-mechanism}
\begin{tabular}{@{}lrrrr@{}}
\toprule
Support & $n$ & Lower-$A$ & Selection-dom.\ & Hidden reversal \\
\midrule
Supported & 135 & 109 & 95\% & 87\% \\
Sparse & 60 & 46 & 91\% & 63\% \\
Unobserved & 75 & 46 & 50\% & 37\% \\
\midrule
All & 270 & 201 & 84\% & 70\% \\
\bottomrule
\end{tabular}
\end{table}

\FloatBarrier

\subsection{Loss versus LP surplus}
\label{sec:num-surplus}
\label{sec:results-frontier}
\label{sec:results-selectors}
\label{sec:results-reversal}

Observed LVR is not the LP objective. Table~\ref{tab:selectors}
asks whether service-constrained loss minimization selects the same
policy as LP-relative surplus maximization. On the training grid, the
gross-loss minimizer differs from the surplus maximizer in 158 of 270
cell--target problems (79 of 135 with direct empirical joint support).

\begin{table}[H]
\centering
\small
\caption{Service-constrained selector disagreement on the training grid.
Entries count cell--target problems on which the two constrained
selectors differ. Shares use denominators $270$ (all) and $135$ (direct
empirical joint support).}
\label{tab:selectors}
\begin{tabular}{@{}lcccc@{}}
\toprule
 & \multicolumn{2}{c}{All cells} &
   \multicolumn{2}{c}{Emp.\ supported} \\
\cmidrule(lr){2-3}\cmidrule(lr){4-5}
Contrast & $n$ & share & $n$ & share \\
\midrule
$\arg\min A$ vs $\arg\max U^{\mathrm{rel}}$
  & 158 & 0.59 & 79 & 0.59 \\
$\arg\min L$ vs $\arg\max U^{\mathrm{rel}}$
  & 196 & 0.73 & 90 & 0.67 \\
$\arg\min A$ vs $\arg\min L$
  & 100 & 0.37 & 43 & 0.32 \\
\bottomrule
\end{tabular}
\end{table}

\begin{figure}[t]
\centering
\includegraphics[width=0.92\textwidth]{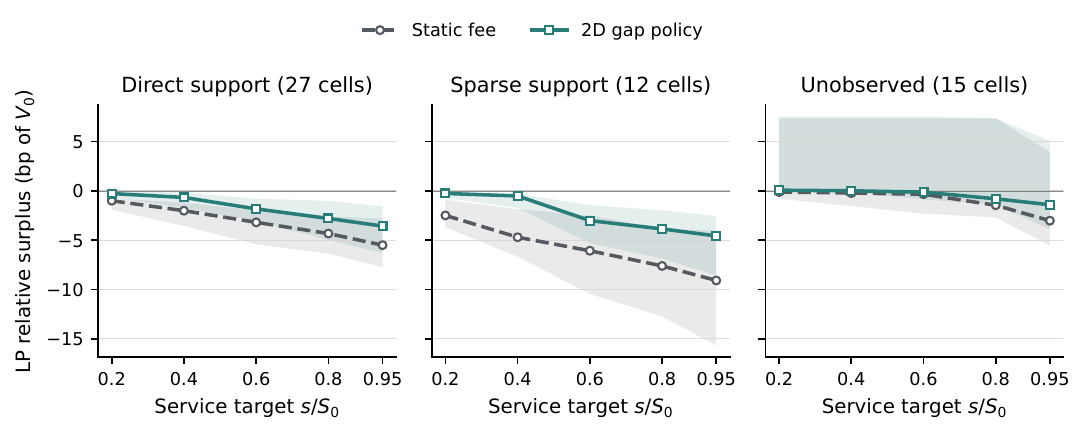}
\caption{Service-constrained LP-relative surplus frontiers on the
training grid. Lines show the median static and gap-sensitive frontier
within each empirical-support class; bands span the interquartile range
across calibrated cells. Policies selected on training pass the
validation evidence gate in 237 of 270 cell--target comparisons,
including 121 of 135 with direct empirical joint support. These are
validation-level gates, not simultaneous inference.}
\label{fig:m3-frontier}
\end{figure}

Figure~\ref{fig:m3-frontier} shows the corresponding
service-constrained surplus frontiers. Of the 158 training-grid
disagreements $\pi_A^\star(s)\neq\pi_U^\star(s)$, 82 retain
$\Delta A<0$ for $\pi_A^\star$ versus $\pi_U^\star$ on validation seeds;
the remaining 76 do not. Among those 82, only 30\% are
selection-dominated and 24\% exhibit hidden reversal.
Loss-versus-surplus disagreement is therefore a different object from
the gap-versus-static tape-selection mechanism above.

At the held-out mechanism-boundary state, the same gap-versus-static
pair that lowers adverse loss by approximately 12{,}033 units sacrifices
approximately 25{,}154 units of fee revenue, leaving LP-relative surplus
approximately 13{,}120 units lower at matched service. One-sided 95\%
upper bounds from 400 paired seeds are $\Delta A\le -10{,}487$ and
$\Delta U\le -12{,}833$; the service mismatch is
$1.04\times10^{-4}$ of training $S_0$.

\FloatBarrier

\subsection{Known-truth selected-tape stress test}
\label{sec:num-selected-tape}

Mechanism decompositions above target adverse-loss levels $A$. The
sensitivity experiment uses the same ranking estimand as the native
application: signed loss per unit service, $M=L/S$ with $L=A-B$. In the
held-out fee-only ledger, favorable fills are absent ($B\equiv0$), so
$L=A$ pathwise; we still write $L$ to keep the estimand aligned with
Section~\ref{sec:empirical}.

On AMM fills only, write selected moments
$(L_\pi^{O},S_\pi^{O})$ and
\begin{equation*}
  M^{\mathrm{sel}}_{\mathrm{gap}}
  =
  \frac{\Ex[L_{\mathrm{gap}}^{O}]}{\Ex[S_{\mathrm{gap}}^{O}]}
  \approx 6.91,
  \qquad
  M^{\mathrm{sel}}_{\mathrm{static}}
  \approx 8.11,
  \qquad
  \Delta M^{\mathrm{sel}}
  \approx -1.20.
\end{equation*}
Let $\mathrm{Pot}$ denote latent potential demand on the common path,
shared across policies. The simulator's maintained true hidden completion
is the fee-only accounting completion
\begin{equation*}
  h_{L,\pi}^{\mathrm{true}}=0,
  \qquad
  h_{S,\pi}^{\mathrm{true}}
  =
  \Ex[\mathrm{Pot}]-\Ex[S_\pi^{O}].
\end{equation*}
Off-AMM destinations (outside routing and unserved residual) do not
execute against the pool, so they contribute zero to realized AMM signed
loss. The completed ratio is therefore
\begin{equation*}
  M_{\pi}^{\mathrm{completed,true}}
  =
  \frac{\Ex[L_\pi^{O}]+h_{L,\pi}^{\mathrm{true}}}
       {\Ex[S_\pi^{O}]+h_{S,\pi}^{\mathrm{true}}}
  =
  \frac{\Ex[L_\pi^{O}]}{\Ex[\mathrm{Pot}]},
\end{equation*}
with
$\Delta M^{\mathrm{completed,true}}\approx -0.150$. This object is
realized AMM signed loss normalized by total latent demand. It is
\emph{not} the counterfactual AMM loss that would have occurred had every
rejected opportunity been served; that counterfactual would require
potential execution marks for rejected opportunities and is not claimed.

Policy-specific true hidden-mass ratios are
\begin{equation*}
  r_{\mathrm{true},\pi}
  =
  \frac{h_{S,\pi}^{\mathrm{true}}}{\Ex[S_\pi^{O}]}
  =
  \frac{\Ex[\mathrm{Pot}]-\Ex[S_\pi^{O}]}{\Ex[S_\pi^{O}]},
\end{equation*}
so
$r_{\mathrm{true},\mathrm{gap}}\approx 6.988$ and
$r_{\mathrm{true},\mathrm{static}}\approx 6.984$. For the common-budget
ranking frontier we use
$r_{\mathrm{true}}^{\max}=\max\{r_{\mathrm{true},\mathrm{gap}},
r_{\mathrm{true},\mathrm{static}}\}\approx 6.988$. The rectangular class
used for sensitivity is broader than this simulator completion: the
ledger supplies one known point with zero hidden realized AMM loss, whereas
native tapes do not reveal whether unobserved opportunity mass would carry
zero, favorable, or adverse completed marks under another mechanism. The
rectangular class therefore allows nonzero hidden loss marks as a
sensitivity device.

\begin{figure}[t]
\centering
\includegraphics[width=\textwidth]{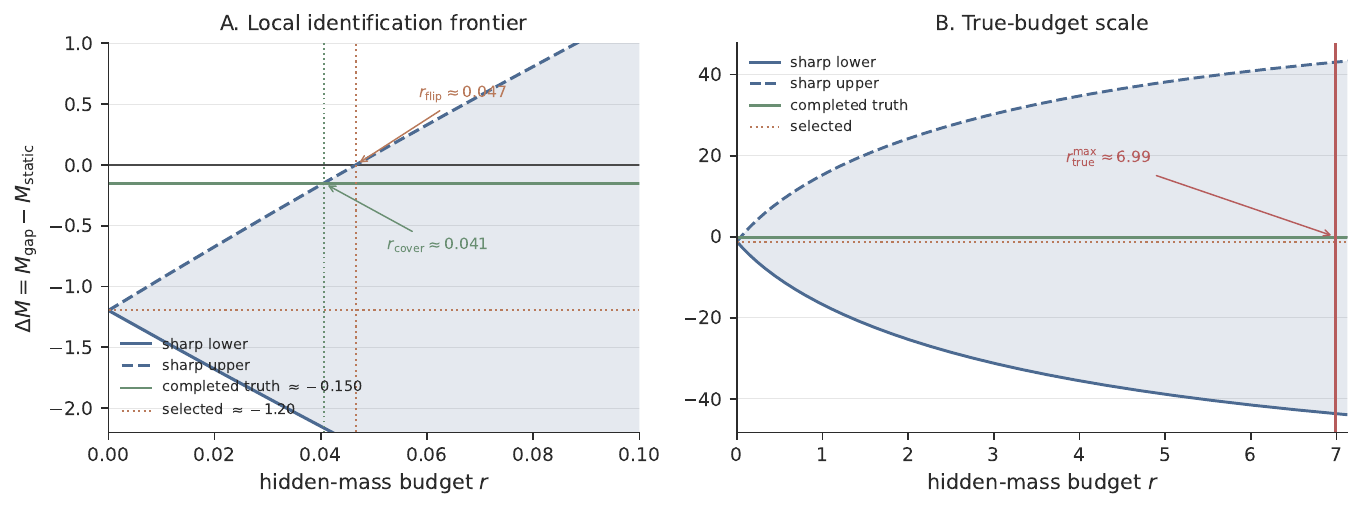}
\caption{Known-truth selected-tape stress test on the held-out ledger
(400 seeds; estimand $M=L/S$, $L=A-B$). Panel~A: local identification
frontier. Panel~B: true-budget scale with policy-specific
$r_{\mathrm{true},\pi}$ and $r_{\mathrm{true}}^{\max}$. The exhibit
separates set containment, directional identification, and
informativeness: the sharp set contains the known completed value, but
directional identification is lost well before the true hidden-mass
budget.}
\label{fig:known-truth}
\end{figure}

Figure~\ref{fig:known-truth} applies that rectangular class to the
selected $(\bar L,\bar S)$ pair. Panel~A shows the local frontier on
$r\in[0,0.10]$: the sharp ranking interval equals
$\{\Delta M^{\mathrm{sel}}\}$ at $r=0$, first contains
$\Delta M^{\mathrm{completed,true}}$ at $r_{\mathrm{cover}}\approx0.041$,
and loses directional identification at
$r_{\mathrm{flip}}\approx0.047$. Panel~B rescales to the true-budget
range. At $r_{\mathrm{true}}^{\max}$,
$\Delta M^{\mathrm{completed,true}}\in I_\Delta(r_{\mathrm{true}}^{\max})$,
but the interval is wide and contains both ranking signs. The sharp set
contains the known completed value, but directional identification is lost
well before the true hidden-mass budget. The selected-tape sign happens to
match the completed truth but cannot be certified from selected fills
alone under the rectangular class.

\FloatBarrier

\section{Native transaction data and sensitivity analysis}
\label{sec:empirical}
\label{sec:native-empirical}

The known-truth study shows what can be learned when policies share an
observed opportunity ledger. The native-data application removes that
ledger. It shows what public transactions identify and uses sensitivity
analysis to delimit the remaining ranking ambiguity. The exercise
compares two incumbent pools on their selected tapes; it is neither a
causal fee-tier estimate nor a counterfactual replay of another policy.

\subsection{Data and market objects}
\label{sec:emp-data}

The candidates are the $5$\,bp and $30$\,bp Uniswap~v3 WETH--USDC pools
over a two-year window (2024--2025), reconstructed with exact
tick-liquidity accounting and public-trade-referenced signed execution
marks. The empirical object is selected loss per unit service,
$M_j=L_j/S_j$, with $L=A-B$. Service is defined as
\begin{equation*}
  S
  =
  \text{quoted notional executed by the pool in the USDC numeraire}.
\end{equation*}
This object measures transaction service actually delivered, is additive
across fills, matches the simulator's served-quantity concept, and is
observable from the native transaction tape. It does not normalize for
capital committed by LPs, does not equal liquidity utilization, and does
not remove differences in tick placement, depth, or LP composition; those
differences are part of the incumbent selected mechanism and motivate the
common-support diagnostic. Quoted notional therefore does not produce a
causal or capital-efficiency-adjusted comparison between the fee tiers.
Data construction and quality checks are described in the Online
Supplement; hazard calibration for the numerical study uses the same
tapes' activity, volatility, and arbitrage-compatibility moments.

\subsection{Selected-tape evidence}
\label{sec:emp-selected}

Table~\ref{tab:native-summary} reports full-window selected-tape
aggregates under the last-trade reference. The descriptive selected-tape
ranking is
\[
  M_{5\mathrm{bp}}\approx 0.112,
  \qquad
  M_{30\mathrm{bp}}\approx 0.455,
  \qquad
  \Delta_{\mathrm{native}}
  =
  M_{5\mathrm{bp}}-M_{30\mathrm{bp}}
  \approx -0.342.
\]
The sign is also negative under a one-second VWAP reference. Under the
prespecified common-support rule (time, direction, notional, volatility),
common cells retain about $90\%$ of the $5$\,bp pool's service and
$97\%$ of the $30$\,bp pool's. Common support is a comparability
diagnostic only; it does not identify the full-opportunity ranking.

\begin{table}[t]
\centering
\caption{Selected-tape summary for Uniswap~v3 WETH--USDC pools
(2024--2025; last-trade reference). Service $S$ is quoted notional
executed in the USDC numeraire (Section~\ref{sec:emp-data}); $A$ and $B$
are adverse and favorable execution components in the same units;
$L=A-B$. No capital or utilization normalization is applied.
Common-support retention is the share of each pool's service retained in
jointly occupied cells under the prespecified rule.}
\label{tab:native-summary}
\begin{tabular}{@{}lrrrrrr@{}}
\toprule
Pool & Swaps & Service & $A$ & $B$ & $L=A-B$ & $L/S$ \\
\midrule
5\,bp & 4{,}374{,}390 & $5.28\times10^{7}$ & $9.64\times10^{7}$ &
$9.05\times10^{7}$ & $5.93\times10^{6}$ & 0.112 \\
30\,bp & 342{,}747 & $5.21\times10^{6}$ & $1.38\times10^{7}$ &
$1.14\times10^{7}$ & $2.37\times10^{6}$ & 0.455 \\
\bottomrule
\end{tabular}

\vspace{0.4em}
{\footnotesize Common-support retention: 90\% (5\,bp), 97\% (30\,bp).}
\end{table}

\subsection{Hidden-opportunity sensitivity}
\label{sec:emp-sensitivity}

\begin{proposition}[Rectangular sharp set]
\label{prop:rectangular-main}
Under normalized rectangular hidden-moment bounds on unexecuted
opportunity mass, the sharp identified set for full-opportunity loss per
service is a computable interval. The breakdown frontier is the
hidden-mass threshold at which the ranking sign between two selected tapes
can flip
\citep{manski2003,imbens2004,stoye2009,kaido2019}.
\end{proposition}

Proposition~\ref{prop:rectangular-main} bounds the consequences of
unobserved opportunity mass for the full-opportunity loss-per-service
ranking. It does not separately identify entry and exit components of the
common-path decomposition, nor does it recover $\Delta_{\mathrm{off}}$
from native tapes alone. The formal statement and proof appear in
\ref{sec:appendix-proofs}.

\begin{figure}[t]
\centering
\includegraphics[width=\textwidth]{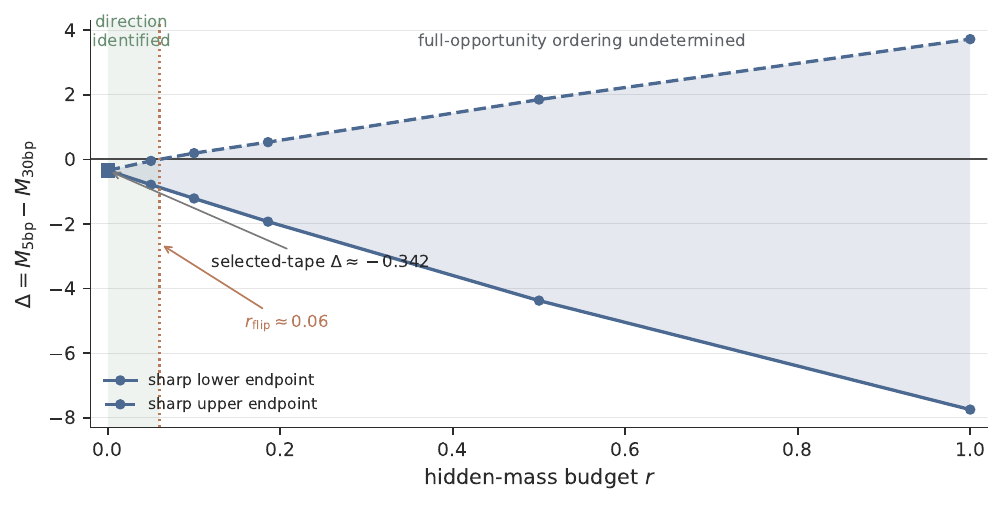}
\caption{Hidden-completion ranking frontier for
$\Delta=M_{5\mathrm{bp}}-M_{30\mathrm{bp}}$ (deterministic sharp-set
endpoints; no sampling content). Left of $r_{\mathrm{flip}}\approx0.06$
the direction is identified under the rectangular class.}
\label{fig:native-frontier}
\end{figure}

Figure~\ref{fig:native-frontier} reports the sharp comparative ranking
set for $\Delta=M_{5\mathrm{bp}}-M_{30\mathrm{bp}}$ under the
prespecified rectangular class. The selected-tape direction survives at
$r=0.05$ with endpoints approximately $[-0.786,-0.048]$; at $r=0.10$ the
interval is approximately $[-1.211,+0.192]$ and contains zero; the
breakdown frontier is $r_{\mathrm{flip}}\approx0.06$. Approximately six
percent is the breakdown value of the sensitivity parameter under the
stated completion class, not an estimate of the true hidden share.
Grid-point values appear in the Online Supplement.

\subsection{Interpreting the hidden-mass budget}
\label{sec:emp-r-interpret}

The sensitivity index $r$ is not an estimate of rejected flow. Under the
maintained normalization it measures admissible hidden service mass
relative to selected service. The breakdown value $r_{\mathrm{flip}}$ is
likewise a threshold of the rectangular class, not an estimate of the true
hidden share. The simulator supplies policy-specific known-truth values
$r_{\mathrm{true},\pi}$; the native application does not point-identify
$r$. Candidate empirical anchors---reverted transactions, replaced
transactions, private order-flow systems, solver or RFQ request logs, MEV
relay data, and CEX routing or intent data---either measure a different
market object, provide only a noisy upper bound, or lack a defensible map
onto the AMM opportunity process. Absent such a mapping, $r$ is retained
as a transparent sensitivity index rather than a calibrated latent share
(Online Supplement audit).

\subsection{What the native tape identifies}
\label{sec:emp-interpret}

The known-truth study shows that exits can reduce measured loss despite
worse common-fill execution, including comparisons in cells with direct
empirical support for the calibration inputs. Native tapes do not reveal
those exits. They identify the selected loss-per-service ranking and its
common-support diagnostics, but not the corresponding full-opportunity
ranking. The sensitivity frontier reports how large an admissible
hidden-mass budget must be before the selected ranking can reverse under
the maintained rectangular class. It therefore reports the robustness of
the transaction-based comparison without treating missing opportunities
as observed data.

\section{Discussion and conclusion}
\label{sec:discussion}
\label{sec:conclusion}
\label{sec:v4hooks}

Transaction-based policy evaluation requires a stable observation law or
an explicit treatment of selection. In programmable markets, the policy
can change both the mark recorded on a fill and the fill measure against
which the mark is aggregated. The marked-process representation makes
that dependence explicit. With a shared opportunity ledger, the
common-path decomposition separates conditional execution changes from
entry and exit. Without that ledger, the selected process does not
generally identify the latent opportunity flow or a counterfactual policy
kernel.

The computational evidence shows that this distinction is material in the
maintained fee-policy environment. Dynamic fees often reduce observed
adverse loss through selected exits, including cases in which loss rises
on common fills. A lower transaction-based loss statistic can therefore
coexist with worse conditional execution or lower
liquidity-provider-relative surplus after foregone fees. On native
Uniswap tapes, the incumbent selected ranking is descriptively well
separated in the observed aggregates. It is not robust to a small
hidden-opportunity budget under the stated rectangular completion class.

The analysis covers fee-only hooks on a fixed curve
\citep{uniswap2024hooks}, with liquidity fixed within each calibrated cell
and deterministic routing conditional on state. These restrictions make
the latent opportunity ledger and the decomposition auditable; they are
not claims about arbitrary hook bytecode. Canonical LVR remains the
appropriate object when the inventory schedule is committed and
participation does not respond beyond the passive mechanism
(Lemma~\ref{lem:passive}).

The same measurement issue arises when custom curves, active liquidity,
or cross-venue routing alter the observed event process. Extending the
economic model to those settings requires endogenous liquidity supply,
equilibrium depth, and venue interaction. Extending the empirical analysis
requires data on requests, routing decisions, or rejected opportunities
that can be linked to the executed tape. In their absence, a sensitivity
parameter should remain a reported assumption rather than be relabeled as
an estimated hidden-flow share.

The practical implication is narrow. An observed transaction statistic
can rank incumbent tapes. It ranks policies on a common opportunity set
only when the selection mechanism is fixed, observed, or sufficiently
restricted. For programmable execution, reporting the selected statistic
together with common-path decomposition where available, service and cash
flows, and a missing-opportunity breakdown frontier gives a more
informative comparison than the transaction statistic alone.

\appendix
\renewcommand{\theproposition}{\Alph{section}.\arabic{proposition}}
\section{Proofs}
\label{sec:appendix-proofs}

This appendix collects proofs of the central formal results. Ancillary
constructions, discrete-time specialization, exact-penalty details, and
empirical tables appear in the Online Supplement.

\subsection{Marked compensator accounting}

\begin{proof}[Proof of Proposition~\ref{prop:compensator-accounting}]
Pathwise,
\[
  A_T^\pi
  =
  \int_{[0,T]\times\mathcal M\times\mathcal Y_+}
  a_t^\pi(m,y,H_{t-}^\pi)\,
  N^\pi(dt,dm,dy)
\]
by definition of the aggregate. Write
$M_{A,T}^\pi=\int a_t^\pi\,(N^\pi-\Lambda^\pi)$. Predictability of
$K_t^\pi$ and of the mark maps, together with
\eqref{eq:integrability}, imply that the stochastic integral against the
compensated random measure $N^\pi-\Lambda^\pi$ is a square-integrable
mean-zero martingale \citep{abgk1993}. Rearrangement yields
\eqref{eq:comp-A}--\eqref{eq:MA}. The same argument applies to
$B_T^\pi$, $S_T^\pi$, $L_T^\pi$, and $\mathrm{Fees}_T^\pi$. Taking
expectations eliminates the martingale terms. Factorizing $\Lambda^\pi$
through fill incidence and the conditional mark then gives
\eqref{eq:expectation-bridge}.
\end{proof}

\subsection{Common-support sequential decomposition}

\begin{proof}[Proof of Proposition~\ref{prop:decomposition}]
On $\mathcal C$, expand the product difference by inserting intermediate
terms:
\begin{align*}
  e^{\pi_1}\bar q^{\pi_1}\bar c^{\pi_1}
  - e^{\pi_0}\bar q^{\pi_0}\bar c^{\pi_0}
  &=
  (e^{\pi_1}-e^{\pi_0})\bar q^{\pi_0}\bar c^{\pi_0}
  + e^{\pi_1}(\bar q^{\pi_1}-\bar q^{\pi_0})\bar c^{\pi_0}\\
  &\quad
  + e^{\pi_1}\bar q^{\pi_1}(\bar c^{\pi_1}-\bar c^{\pi_0}).
\end{align*}
This is \eqref{eq:sequential}. Integrating against $\nu^\circ$ and taking
expectations yields
\eqref{eq:delta-inc}--\eqref{eq:delta-sev}. The complement integral
defines $\Delta_{\mathrm{off}}$ in \eqref{eq:delta-off}. Adding the four
terms recovers $\Ex[A^{\pi_1}]-\Ex[A^{\pi_0}]$ because the integrands
agree with $e\bar q\bar c$ on $\mathcal C\cup\mathcal C^c$, and
off-support extensions of $(\bar q,\bar c)$ on $\{e=0\}$ do not enter the
product. Independence of the total from those extensions follows
immediately.
\end{proof}

\begin{proof}[Proof of Corollary~\ref{cor:deterministic-decomp}]
Deterministic routing forces $e^\pi\in\{0,1\}$ and a degenerate
conditional kernel on fills. Restricting to $\mathcal C$ forces
$e^{\pi_0}=e^{\pi_1}=1$, so $\Delta_{\mathrm{inc},\mathcal C}=0$ and all
extensive-margin mass is recorded in $\Delta_{\mathrm{off}}$. Entry and
exit are the two one-sided subsets of $\mathcal C^c$ on which exactly one
policy fills.
\end{proof}

\subsection{Selected-law observational equivalence}

\begin{proof}[Proof of Proposition~\ref{prop:native-nonid}]
Under Assumption~\ref{ass:obs-product}, the public compensator
$\bar\Lambda^{\pi,\mathrm{obs}}$ is already predictable with respect to
$\mathbb F^{\pi,\mathrm{obs}}$. Its dual predictable projection
therefore coincides with $\bar\Lambda^{\pi,\mathrm{obs}}$. The law of
$N^{\pi,\mathrm{obs}}$ therefore determines
$\Lambda^{\pi,\mathrm{obs}}$ up to predictable indistinguishability. The
same law does not determine a unique factorization into $\nu^\circ$ and
$K^\pi$: any pair with the same pushforward product is observationally
equivalent on the public filtration. A finite sample estimates functionals
of the public selected law only. The common-path components in
Proposition~\ref{prop:decomposition} require either a shared latent
ledger or additional structure linking the two native filtrations;
unrelated public tapes supply neither.
\end{proof}

\begin{theorem}[Selected-law observational equivalence]
\label{thm:selected-equivalence}
Fix a feasible latent opportunity measure $\nu^\circ$ and a predictable
policy kernel $K^\pi$ that generate a public selected process
$N^{\pi,\mathrm{obs}}$ with compensator $\Lambda^{\pi,\mathrm{obs}}$
under Assumption~\ref{ass:obs-product}. Let $\mu$ be a predictable
nonnegative measure on opportunities that the policy never selects:
$e_t^\pi(m,H_{t-}^\pi)=0$ $\mu$-a.e. Define
$\nu^{\circ\prime}=\nu^\circ+\mu$ and augment the kernel so that the added
support has zero AMM selection probability. Then the law of
$N^{\pi,\mathrm{obs}}$ and its canonical compensator
$\Lambda^{\pi,\mathrm{obs}}$ are unchanged, while latent opportunity mass
and completed service moments can change.
\end{theorem}

\begin{proof}[Proof of Theorem~\ref{thm:selected-equivalence}]
On the original support of $\nu^\circ$, the kernel is unchanged, so the
selected-fill compensator factor $e^\pi\,d\nu^\circ$ is unchanged. On the
added support of $\mu$, the augmented kernel places all mass on $Q=0$
(or routed-away destinations), hence $e^\pi=0$ and the contribution to
$N^\pi$ and to $N^{\pi,\mathrm{obs}}$ is zero. Therefore the public
selected process and its dual predictable projection are identical under
$(\nu^\circ,K^\pi)$ and $(\nu^{\circ\prime},K^{\pi\prime})$. Latent mass
$\nu^{\circ\prime}([0,T]\times\mathcal M)$ strictly exceeds
$\nu^\circ([0,T]\times\mathcal M)$ whenever $\mu$ is nontrivial, and the
completed-service denominator $\Ex[S^{O}]+\Ex[h_S]$ rises by the
$\mu$-integral of potential demand while selected moments
$(\Ex[L^{O}],\Ex[S^{O}])$ remain fixed.
\end{proof}

\begin{corollary}[Ranking non-identification]
\label{cor:ranking-nonid}
There exist two admissible hidden completions with identical native
selected-tape laws for two policies $\pi_0,\pi_1$ but different completed
loss-per-service rankings $M^{\mathrm{completed}}=
(L^{O}+h_L)/(S^{O}+h_S)$. In particular, one can choose completions so
that the completed ranking reverses while the selected-tape ranking
$L^{O}/S^{O}$ remains fixed.
\end{corollary}

\begin{proof}[Proof of Corollary~\ref{cor:ranking-nonid}]
Start from any selected moments
$(\bar L_j^{O},\bar S_j^{O})$ with
$\Delta^{O}=\bar L_1^{O}/\bar S_1^{O}-\bar L_0^{O}/\bar S_0^{O}<0$.
Apply Theorem~\ref{thm:selected-equivalence} separately to each policy by
adding hidden mass only on never-selected opportunities. Assign to policy
$1$ a hidden atom with high adverse mark and to policy $0$ a hidden atom
with low (or favorable) mark, scaled so that completed ratios reverse
while selected moments are untouched. The selected-tape ranking remains
$\Delta^{O}$; the completed ranking changes. Feasibility follows because
the added mass is never selected, so public selected laws are unchanged.
\end{proof}

\subsection{Rectangular sharp set}

Work in normalized hidden-moment space. For a selected tape with observed
selected expected loss and service $(\bar L^O,\bar S^O)$ and selected mass
$\omega^O>0$, write hidden moments per unit selected mass as
$\bar h=h/\omega^O$. Full-opportunity loss per service is
\[
  M(r,\ell,s)
  =
  \frac{\bar L^O+r\ell}{\bar S^O+rs}.
\]
Maintain the rectangular class
\[
  \bar H(\bar r)
  =
  \big\{
    (r\ell,rs):
    r\in[0,\bar r],\
    \ell\in[\ell_{lo},\ell_{hi}],\
    s\in[s_{lo},s_{hi}]
  \big\}
\]
with $0\le s_{lo}\le s_{hi}$ and
$\inf_{r,s}\{\bar S^O+rs\}>0$.

\begin{proposition}[Rectangular sharp set]
\label{prop:rectangular}
Under the normalized rectangular class above, the image
$\mathcal I(\bar r)=\{M(r,\ell,s):(r,\ell,s)\in
[0,\bar r]\times[\ell_{lo},\ell_{hi}]\times[s_{lo},s_{hi}]\}$
is a compact interval attained at finitely many corners
$r\in\{0,\bar r\}$, $\ell\in\{\ell_{lo},\ell_{hi}\}$,
$s\in\{s_{lo},s_{hi}\}$. For two tapes with independent completions in
the product class, the sharp ranking set is the Minkowski difference
$[\underline M_1-\overline M_2,\ \overline M_1-\underline M_2]$. The
breakdown frontier is
$r^\dagger=\inf\{r\ge0:0\in\mathcal I_\Delta(r)\}$ when
$\Delta^O<0$ at $r=0$.
\end{proposition}

\begin{proof}[Proof of Propositions~\ref{prop:rectangular-main}
and~\ref{prop:rectangular}]
Proposition~\ref{prop:rectangular-main} is the informal statement of
Proposition~\ref{prop:rectangular}. Under denominator separation, $M$ is
continuous on a compact connected domain, so its image is a compact
interval. For fixed $(\ell,s)$,
\[
  \partial_r M
  =
  \frac{\ell\bar S^O-\bar L^O s}{(\bar S^O+rs)^2}
\]
has $r$-independent sign, so extrema over $r$ occur at $0$ or $\bar r$.
For fixed $(r,s)$, $M$ is affine in $\ell$, so extrema occur at
$\ell$-endpoints. For fixed $(r,\ell)$,
\[
  \partial_s M
  =
  -\frac{r(\bar L^O+r\ell)}{(\bar S^O+rs)^2}
\]
has $s$-independent sign, so extrema occur at $s$-endpoints. Starting
from a global maximizer and successively replacing each coordinate by an
optimizing endpoint therefore attains the upper endpoint at a corner;
the same argument yields the lower endpoint. Sharpness relative to the
maintained rectangular class follows by placing, for each admissible
$(r,\ell,s)$, an off-support hidden atom of mass $r$ with marks
$(\ell,s)$ (or the zero measure if $r=0$), which leaves the selected-tape
law unchanged. Independent pool completions yield the Minkowski
difference for the ranking. Nestedness and continuity of the endpoint
maps in $r$ imply that $r^\dagger$ is well defined as the first budget at
which $0$ enters the ranking interval.
\end{proof}

\section*{Declaration of generative AI and AI-assisted technologies in
the manuscript preparation process}
During the preparation of this work, the author used OpenAI Codex to
support manuscript organization and language editing. After using this
service, the author reviewed and edited the content as needed and takes
full responsibility for the content of the published article.

\bibliographystyle{elsarticle-harv}
\bibliography{references}

\end{document}